\PassOptionsToPackage{unicode}{hyperref}
\PassOptionsToPackage{hyphens}{url}
\PassOptionsToPackage{dvipsnames,svgnames,x11names}{xcolor}
\documentclass[
  12pt]{article}

\usepackage{amsmath,amssymb}
\usepackage{iftex}
\ifPDFTeX
  \usepackage[T1]{fontenc}
  \usepackage[utf8]{inputenc}
  \usepackage{textcomp}
\else
  \usepackage{unicode-math}
  \defaultfontfeatures{Scale=MatchLowercase}
  \defaultfontfeatures[\rmfamily]{Ligatures=TeX,Scale=1}
\fi
\usepackage{lmodern}
\ifPDFTeX\else  
\fi
\IfFileExists{upquote.sty}{\usepackage{upquote}}{}
\IfFileExists{microtype.sty}{%
  \usepackage[]{microtype}
  \UseMicrotypeSet[protrusion]{basicmath}
}{}
\makeatletter
\@ifundefined{KOMAClassName}{%
  \IfFileExists{parskip.sty}{%
    \usepackage{parskip}
  }{%
    \setlength{\parindent}{0pt}
    \setlength{\parskip}{6pt plus 2pt minus 1pt}}
}{%
  \KOMAoptions{parskip=half}}
\makeatother
\usepackage{xcolor}
\makeatletter
\ifx\paragraph\undefined\else
  \let\oldparagraph\paragraph
  \renewcommand{\paragraph}{
    \@ifstar
      \xxxParagraphStar
      \xxxParagraphNoStar
  }
  \newcommand{\xxxParagraphStar}[1]{\oldparagraph*{#1}\mbox{}}
  \newcommand{\xxxParagraphNoStar}[1]{\oldparagraph{#1}\mbox{}}
\fi
\ifx\subparagraph\undefined\else
  \let\oldsubparagraph\subparagraph
  \renewcommand{\subparagraph}{
    \@ifstar
      \xxxSubParagraphStar
      \xxxSubParagraphNoStar
  }
  \newcommand{\xxxSubParagraphStar}[1]{\oldsubparagraph*{#1}\mbox{}}
  \newcommand{\xxxSubParagraphNoStar}[1]{\oldsubparagraph{#1}\mbox{}}
\fi
\makeatother

\usepackage{longtable,booktabs,array}
\usepackage{calc}
\usepackage{etoolbox}
\makeatletter
\patchcmd\longtable{\par}{\if@noskipsec\mbox{}\fi\par}{}{}
\makeatother
\IfFileExists{footnotehyper.sty}{\usepackage{footnotehyper}}{\usepackage{footnote}}
\makesavenoteenv{longtable}
\usepackage{graphicx}
\makeatletter
\def\maxwidth{\ifdim\Gin@nat@width>\linewidth\linewidth\else\Gin@nat@width\fi}
\def\maxheight{\ifdim\Gin@nat@height>\textheight\textheight\else\Gin@nat@height\fi}
\makeatother
\setkeys{Gin}{width=\maxwidth,height=\maxheight,keepaspectratio}
\makeatletter
\def\fps@figure{htbp}
\makeatother

\usepackage[a4paper,textwidth=160mm,textheight=672pt,centering]{geometry}
\makeatletter
\@ifpackageloaded{caption}{}{\usepackage{caption}}
\AtBeginDocument{%
\ifdefined\contentsname
  \renewcommand*\contentsname{Table of contents}
\else
  \newcommand\contentsname{Table of contents}
\fi
\ifdefined\listfigurename
  \renewcommand*\listfigurename{List of Figures}
\else
  \newcommand\listfigurename{List of Figures}
\fi
\ifdefined\listtablename
  \renewcommand*\listtablename{List of Tables}
\else
  \newcommand\listtablename{List of Tables}
\fi
\ifdefined\figurename
  \renewcommand*\figurename{Figure}
\else
  \newcommand\figurename{Figure}
\fi
\ifdefined\tablename
  \renewcommand*\tablename{Table}
\else
  \newcommand\tablename{Table}
\fi
}
\@ifpackageloaded{float}{}{\usepackage{float}}
\floatstyle{ruled}
\@ifundefined{c@chapter}{\newfloat{codelisting}{h}{lop}}{\newfloat{codelisting}{h}{lop}[chapter]}
\floatname{codelisting}{Listing}

\makeatother
\makeatletter
\@ifpackageloaded{caption}{}{\usepackage{caption}}
\@ifpackageloaded{subcaption}{}{\usepackage{subcaption}}
\makeatother

\ifLuaTeX
  \usepackage{selnolig}
\fi
\usepackage[]{natbib}
\usepackage{bookmark}

\IfFileExists{xurl.sty}{\usepackage{xurl}}{}
\hypersetup{
  pdftitle={Dimension Reduction When the Type of Signal Is Unknown},
  pdfauthor={Doudou Zhou},
  pdfkeywords={Amortized inference; Data visualization; Exchangeable array; Foundation model; Latent position; Wasserstein distance},
  colorlinks=true,
  linkcolor={blue},
  filecolor={Maroon},
  citecolor={Blue},
  urlcolor={Blue},
  pdfcreator={LaTeX}}

\let\paragraph\oldparagraph
\let\subparagraph\oldsubparagraph
\usepackage{amsmath,amssymb,amsthm,mathtools}
\usepackage{bm}
\usepackage{booktabs,multirow,array,colortbl}
\usepackage{enumitem}
\usepackage[capitalise,noabbrev,nameinlink]{cleveref}
\AtBeginDocument{\crefname{appendix}{Supplementary}{Supplementaries}\Crefname{appendix}{Supplementary}{Supplementaries}\crefname{subappendix}{Supplementary}{Supplementaries}\Crefname{subappendix}{Supplementary}{Supplementaries}}

\newtheorem{theorem}{Theorem}
\newtheorem{proposition}{Proposition}

\theoremstyle{definition}

\newcommand{\RR}{\mathbb{R}}
\newcommand{\EE}{\mathbb{E}}
\newcommand{\PP}{\mathbb{P}}

\newcommand{\bX}{\mathbf{X}}
\newcommand{\bZ}{\mathbf{Z}}
\newcommand{\bY}{\mathbf{Y}}
\newcommand{\bT}{\mathbf{T}}
\newcommand{\bS}{\mathbf{S}}

\newcommand{\bK}{\mathbf{K}}

\newcommand{\bO}{\mathbf{O}}

\newcommand{\bI}{\mathbf{I}}
\newcommand{\bx}{\mathbf{x}}
\newcommand{\bz}{\mathbf{z}}
\newcommand{\by}{\mathbf{y}}

\newcommand{\Var}{\operatorname{Var}}

\newcommand{\tp}{^{\top}}
\newcommand{\norm}[1]{\lVert #1\rVert}
\newcommand{\nF}[1]{\lVert #1\rVert_{\mathrm F}}

\usepackage[section]{placeins}

\newcommand{\sref}[1]{\hyperref[#1]{Supplementary~\ref*{#1}}}
\newcommand{\srefs}[2]{\hyperref[#1]{Supplementary~\ref*{#1}} and \hyperref[#2]{\ref*{#2}}}
\renewcommand{\harvardurl}[1]{\url{#1}}

\def\titlefull{Dimension Reduction When the Type of Signal Is Unknown}

\begin{document}

\def\spacingset#1{\renewcommand{\baselinestretch}%
{#1}\small\normalsize} \spacingset{1}

\title{\bf \titlefull}
  \author{Doudou Zhou\\
    Department of Statistics and Data Science\\
    National University of Singapore\\
    \texttt{ddzhou@nus.edu.sg}}
  \date{}
  \maketitle

\bigskip
\begin{abstract}
In dimension reduction, the quantity that the coordinates should represent is unobserved and rarely specified. Existing methods optimize a fixed objective function, so signals that it does not measure are lost, and their results depend on tuning parameters. We define an estimand, the latent position of each observation, through distances between the distributions that generate the observations. It requires no parametric model, contains the target of principal component analysis as a special case, and is identifiable when observations and variables are exchangeable. We prove that a method based on a single distance chosen in advance cannot be efficient for more than one type of signal, whereas the posterior mean of the positions adapts to the signal. We therefore introduce PLACE (Pretrained LAtent Coordinate Estimation), a foundation model trained on simulated data to approximate this posterior mean. Without tuning, it returns coordinates, a visualization, a suggested number of dimensions, and the expected error of each position. In simulations, PLACE is always close to or better than the best existing method, whereas every existing method fails for at least one type of data. For real data, it is more stable when computed variables are added and improves visualization, clustering, and hypothesis testing.
\end{abstract}

\noindent%
{\it Keywords:} Amortized inference; Data visualization; Exchangeable array; Foundation model; Latent position; Wasserstein distance.
\vfill

\newpage
\spacingset{1.655}
\setlength{\textfloatsep}{14pt plus 2pt minus 3pt}\setlength{\intextsep}{10pt plus 2pt minus 2pt}

\section{Introduction}\label{sec:intro}

Given $n$ observations of $p$ variables, dimension reduction aims to represent each observation by $d<p$ coordinates that retain the structure of the data. The coordinates are used to visualize the data and as the input to clustering, regression, and hypothesis testing, for example in genomics, neuroscience, and image analysis. Existing methods differ in the objective function that they optimize. Principal component analysis (PCA) maximizes the variance of a linear projection of the data, and multidimensional scaling (MDS) minimizes the discrepancy between the pairwise distances before and after the reduction. To accommodate nonlinear structure, Isomap \citep{tenenbaum2000global} uses distances along a neighborhood graph, locally linear embedding (LLE) \citep{roweis2000nonlinear} reconstructs each observation from its neighbors, spherelets \citep{li2022efficient} approximate the data locally by spheres, and the kernel-spectral embedding \citep{ding2023learning,hu2026adaptive} uses the leading eigenvectors of a kernel matrix. For visualization, t-distributed stochastic neighbor embedding (t-SNE) \citep{vandermaaten2008visualizing}, uniform manifold approximation and projection (UMAP) \citep{mcinnes2018umap}, PHATE \citep{moon2019visualizing}, PaCMAP \citep{wang2021understanding}, and densMAP \citep{narayan2021assessing} are based on the neighborhoods of the observations, and the meta-visualization \citep{ma2023spectral} combines several visualizations.

\begin{figure}[!htbp]
\centering\spacingset{1}
\includegraphics[width=.96\textwidth]{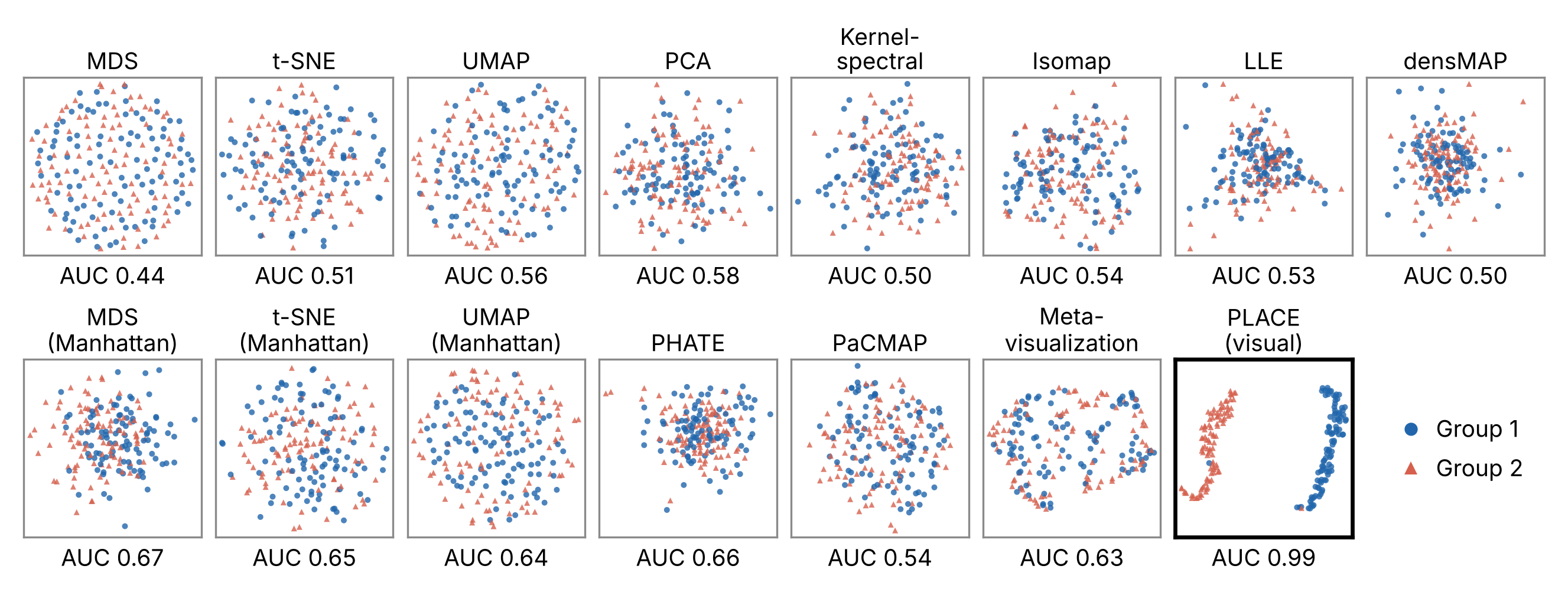}
\caption{Visualizations obtained by each method in the example with a difference in the variances. The AUC is the area under the receiver operating characteristic curve for predicting the group of an observation from its $10$ nearest neighbors, where $0.5$ corresponds to random guessing.}\label{fig:third}
\end{figure}

While these methods have been successful in many applications, the objective function is fixed before the data are seen, and a signal that it does not measure is lost. To illustrate this, consider a data set with $200$ observations and $100$ independent normal variables, where the observations form two groups of equal size. All variables have mean zero in both groups. For a random half of the variables, the variance in the first group is twice the variance in the second group, and for the other variables, it is half the variance in the second group. \Cref{fig:third} shows the results of $11$ existing methods and of the method proposed in this paper, Pretrained LAtent Coordinate Estimation (PLACE), where the details are given in Supplementary~A. The existing methods separate the two groups poorly or not at all, whereas PLACE separates them almost completely. The reason is that the existing methods are based on distances between the observations. By default, they use the Euclidean distance, and the expected squared distance between two observations is the same within and between the groups. PCA of the squared variables separates the groups but fails for other signals (Supplementary~A).

Every distance that is chosen in advance has the same limitation. Suppose that two groups differ slightly in one feature of the distributions, for example the variance. We prove in \cref{sec:invariance} under regularity conditions that, as the number of variables increases, a method based on the distance is at most as accurate as the optimal method applied to only a proportion of the variables. This proportion depends on the feature, and for uncorrelated features, such as the mean and the variance of normal data, the proportions sum to at most one. A distance chosen in advance therefore cannot be efficient for more than one type of signal. This agrees with the experience in clustering \citep{chen2026high} and two-sample testing \citep{cai2026mates}, where a given method is often sensitive only to some types of differences.

We propose an estimator that avoids this loss. Suppose, for example, that the groups differ either in the mean or in the variance, and that it is unknown in which. Every method based on a single distance is then inefficient in at least one of the two cases. Our estimator, which PLACE approximates with a neural network, is the posterior mean of the similarities between the observations and combines the evidence for both cases. We prove that the larger of its two errors is smaller than for every method based on a single distance. If the signal is strong, it is as accurate as if it were known what differs (\cref{sec:mixture}).

Even when the objective function is appropriate, the output can be difficult to interpret. It changes when a variable is rescaled, unless all variables are standardized, and when variables are added that are computed from the others, such as the body mass index in addition to height and weight. We show in \cref{sec:invariance} that a single variable dominates the results of PCA and t-SNE if it is copied sufficiently often. In visualizations, an unsuitable value of a tuning parameter such as the perplexity can lead to clusters that do not exist \citep{wattenberg2016how,lin2024calibrating}, and the distances between clusters and their spread are not necessarily preserved \citep{chari2023specious,bergam2026tsne}. Finally, the output does not indicate how much of the underlying structure has been recovered.

All these difficulties arise because the estimand of dimension reduction, namely the quantity that the coordinates are supposed to represent, is not observed and usually left unspecified. In supervised learning, the outcome is observed, and predictions can be compared with it on held-out data. Autoencoders \citep{hinton2006reducing} use the data themselves as the outcome, and the coordinates are not identifiable, since very different coordinates can yield the same reconstruction. Latent variable models, including factor analysis \citep{bartholomew2011latent}, probabilistic PCA \citep{tipping1999probabilistic}, the Gaussian process latent variable model \citep{lawrence2005probabilistic}, and latent space models for networks \citep{hoff2002latent}, do specify the estimand. However, it is tied to a particular model, and signals that the model does not include, such as the difference in the variances in \cref{fig:third}, are missed.

Once the estimand is specified, its value is known for simulated data. We can then pretrain a neural network, that is, train it once on many simulated data sets and apply it to new data sets without further training. This approach has achieved strong performance in prediction with tabular data \citep{muller2022transformers,hollmann2025accurate,qu2026tabicl}. It has also been used for clustering \citep{marszalek2025zeus,zhao2026tabclustpfn}, the computation of principal components \citep{he2025learning}, and posterior inference in latent factor models \citep{reuter2025can}. Other networks are trained to reproduce the visualizations of t-SNE or UMAP \citep{espadoto2020deep,dai2026autodv} and can miss the same signals. To our knowledge, all pretrained models for dimension reduction of general data rely on an existing method or a particular model.

In this paper, we formulate dimension reduction as an estimation problem. We first define the latent position of an observation without specifying a model. We only assume that the order of the observations and variables carries no information. As explained in \cref{sec:position}, each value in the data set is then a single draw from a distribution that depends on the observation and the variable. Two observations with the same distributions differ only by noise and should have the same position. In general, we measure the difference between two observations by the Wasserstein distance between their distributions, averaged over the variables, and define the latent positions as vectors whose Euclidean distances are proportional to these distances. The latent positions are defined by the variables that were originally measured and do not depend on how the data were processed afterwards. We show in \cref{sec:theory} that they exist, are unique up to a rotation and reflection, and can be estimated consistently from these variables as the numbers of observations and variables increase, without restricting the form of the distributions. Groups that differ only in the variance, as in \cref{fig:third}, have different positions. In a factor model, the latent positions agree with the target of PCA.

Based on this definition, we derive a loss function that is equivalent to the squared difference between the estimated and the true positions. Our estimator is its minimizer, the posterior mean, which has the smallest expected error among all functions of the data. PLACE, the network that approximates it, is pretrained on data sets simulated from a broad range of mechanisms, and we bound the loss in accuracy of the posterior mean that results from not knowing the mechanism of the data (\cref{sec:mixture}). The architecture of PLACE is derived from a likelihood. We show that for small differences in any feature of the distributions, the evidence for the similarity of two observations is approximately a weighted sum over the variables of products of score functions. Each layer has the form of one step of gradient ascent for the similarities, and the network learns the weights and the functions. Since the functions adapt to the data, PLACE is not limited to one type of signal.

By construction, the output of PLACE does not depend on the units or the order of the variables. Methods based on the Euclidean distance are invariant to rotations of the data. We prove that a method with both properties retains no information when the number of variables is large. PLACE requires neither a distance nor tuning parameters and returns the coordinates in any dimension, a two-dimensional visualization, and a suggested number of dimensions. It also estimates the proportion of the position that is recovered, which indicates whether the data contain structure, and the expected error of each observation.

In simulation studies (\cref{sec:simulation}), PLACE is the most accurate method or close to it for every mechanism considered, whereas each of the other methods fails for some mechanisms. The errors that it reports agree on average with the actual errors. For real data sets (\cref{sec:realdata}), its coordinates are much more stable than those of existing methods when computed variables are added, and PLACE improves visualization, clustering, ordering, and hypothesis testing on average.
\section{Method}\label{sec:method}

\subsection{The latent position}\label{sec:position}

Let $\bX^{\circ}=(x_{ij}^{\circ})\in\RR^{n\times p_0}$ contain the values of $p_0$ variables for $n$ observations, where every variable is measured directly. We call these variables the original variables. The observed data set $\bX=(x_{ij})\in\RR^{n\times p}$ can be a processed version of $\bX^{\circ}$ with a different number of variables. For example, income may be recorded in categories, and some variables may be computed from others. We write $\bx_i$ for observation $i$ and $\bx_{\cdot j}$ for variable $j$ of $\bX$.

The target of dimension reduction should not be affected by the processing, which is often unknown, or by the random variation of the values. We define it by the distributions from which the values of the original variables are drawn and estimate it from $\bX$. We do not specify a model for these distributions and only assume that the order of the observations and variables carries no information, as is implicit in methods such as PCA, t-SNE, and UMAP. To formalize this, we assume that $\bX^{\circ}$ consists of the first $n$ rows and $p_0$ columns of an infinite array whose distribution does not change when its rows or its columns are permuted. By the Aldous--Hoover theorem \citep{aldous1981representations}, every such array can be written as
\begin{equation}\label{eq:array}
x_{ij}^{\circ}=f(\xi_i,\eta_j,\zeta_{ij}),
\end{equation}
where $f$ is an unknown and possibly random function, and the $\xi_i$, $\eta_j$, and $\zeta_{ij}$ are independent uniform random variables on $[0,1]$ that are independent of $f$ and represent the observations, the variables, and the noise, respectively. In factor analysis, for example, $\xi_i$ determines the factors $\mathbf{u}_i$ of observation $i$, and $\eta_j$ determines the loadings $\bm\lambda_j$ of variable $j$. Let $P_{ij}$ be the conditional distribution of $x_{ij}^{\circ}$ given $f$, $\xi_i$, and $\eta_j$ (see \cref{tab:models} for examples). Given these quantities, the $x_{ij}^{\circ}$ are independent, and the joint distribution of the $p_0$ variables for observation $i$ is the product of $P_{i1},\dots,P_{ip_0}$, which contains all systematic information about observation $i$. The variables can still be correlated over the observations through $\xi_i$.

The distance between two observations should be zero if their distributions agree. In general, we define the squared distance between observations $i$ and $i'$ as the average of the squared Wasserstein distances between their distributions,
\begin{equation}\label{eq:distance}
D_{ii'}^2=\frac1{p_0}\sum_{j=1}^{p_0}\frac{W_2^2(P_{ij},P_{i'j})}{v_j},\qquad W_2^2(P,P')=\int_0^1\bigl\{F_P^{-1}(t)-F_{P'}^{-1}(t)\bigr\}^2dt,
\end{equation}
where $F_P^{-1}$ is the quantile function of $P$, $v_j$ is the variance of the average distribution $n^{-1}\sum_iP_{ij}$ of variable $j$, which we assume to be finite, and the ratio is set to zero if $v_j=0$. The division by $v_j$ means that every variable is scaled to have variance one. Since the joint distributions of the observations are products, $p_0D_{ii'}^2$ is the squared Wasserstein distance between the joint distributions of the scaled variables for observations $i$ and $i'$. If two distributions differ only in location, the Wasserstein distance \citep[see][]{panaretos2019statistical} equals the absolute difference between their means, and $D_{ii'}$ is a Euclidean distance between vectors of means, as in PCA and MDS. Unlike the total variation distance, the Wasserstein distance also increases as two distributions that do not overlap move apart. Moreover, $W_2(P,P')$ is the $L^2$ distance between the two quantile functions, which implies that there are $n$ points whose Euclidean distances are exactly equal to the distances $D_{ii'}$. That is, there exists a matrix $\bZ_0\in\RR^{n\times(n-1)}$ whose rows $\bz_{01},\dots,\bz_{0n}$ satisfy $\sum_{i=1}^n\bz_{0i}=\mathbf{0}$ and
\begin{equation}\label{eq:position}
\norm{\bz_{0i}-\bz_{0i'}}=D_{ii'}\qquad\text{for all }i\text{ and }i',
\end{equation}
and it is unique up to a rotation and reflection (\cref{thm:position}). Since only relative distances matter, we rescale it to $\bZ=\sqrt n\,\bZ_0/\nF{\bZ_0}$, where $\nF{\cdot}$ is the Frobenius norm and $\bZ=\mathbf{0}$ if all distances are zero. We call the $i$th row $\bz_i$ of $\bZ$ the latent position, or simply the position, of observation $i$. It does not depend on the units of the variables, and additional variables that contain only noise do not change it, because they add zero to the sum in \eqref{eq:distance}. The positions of $n$ observations lie in a space of $n-1$ dimensions, but fewer are often sufficient, for example, $q$ in factor analysis with $q$ factors and $G-1$ in a mixture model with $G$ components. For factor analysis, only squared differences have this property (\cref{prop:squares}). \citet{feitelberg2026distributional} used a similar distance for matrix completion with repeated measurements. Here, each $P_{ij}$ yields only one value.

\cref{tab:models} gives the Wasserstein distance for five common models. In factor analysis and in nonlinear factor models, such as the Gaussian process latent variable model and the latent metric model \citep{whiteley2026statistical} with identically distributed errors, only the means of the variables differ between the observations. Up to a constant factor, the latent positions are then the principal component scores of the means of the scaled variables, which are the target of PCA. In a mixture model, the observations from the same component have the same position. Beyond these models, two observations whose distributions differ only in the skewness or in the tails also have different positions.

\begin{table}[!htbp]
\centering\spacingset{1}
\caption{Squared Wasserstein distance between observations $i$ and $i'$ for variable $j$ under several models. Here, $\mathbf{u}_i$ is a vector of latent factors, $g_i$ is the mixture component of observation $i$, and $Q_{gj}$ is the distribution of variable $j$ in component $g$. The errors $\varepsilon_{ij}$ have mean zero, variance one, and a distribution that does not depend on $i$. In the notation of \eqref{eq:array}, $\mathbf{u}_i$ and $g_i$ are determined by $\xi_i$, the quantities with the index $j$ alone by $\eta_j$, and $\mu_{ij}$ and $\sigma_{ij}$ by both.}\label{tab:models}
\footnotesize
\begin{tabular}{lll}
\toprule
Model & Distribution of $x_{ij}^{\circ}$ & $W_2^2(P_{ij},P_{i'j})$\\
\midrule
Factor analysis, probabilistic PCA & $\mu_j+\bm\lambda_j\tp\mathbf{u}_i+\sigma_j\varepsilon_{ij}$ & $\{\bm\lambda_j\tp(\mathbf{u}_i-\mathbf{u}_{i'})\}^2$\\[2pt]
Nonlinear factor model & $f_j(\mathbf{u}_i)+\sigma_j\varepsilon_{ij}$ & $\{f_j(\mathbf{u}_i)-f_j(\mathbf{u}_{i'})\}^2$\\[2pt]
Mixture model & $Q_{g_ij}$ & $W_2^2(Q_{g_ij},Q_{g_{i'}j})$\\[2pt]
Location-scale model & $\mu_{ij}+\sigma_{ij}\varepsilon_{ij}$ & $(\mu_{ij}-\mu_{i'j})^2+(\sigma_{ij}-\sigma_{i'j})^2$\\[2pt]
Binary data & Bernoulli with mean $\mu_{ij}$ & $|\mu_{ij}-\mu_{i'j}|$\\
\bottomrule
\end{tabular}
\end{table}

\subsection{Estimation target}\label{sec:target}

Since the positions are unique only up to a rotation and reflection, coordinates cannot be compared directly. The matrix $\bZ\bZ\tp$ of the inner products does not change under these operations, and neither does its symmetric square root $\bT=(\bZ\bZ\tp)^{1/2}$, which is our target. The rows of $\bT$ have the same distances as the latent positions, because $\bT\bT\tp=\bZ\bZ\tp$. For any coordinates $\bY\in\RR^{n\times d}$ with $d\le n-1$, let $\bS=(\bY\bY\tp)^{1/2}$. By Theorem 1 of \citet{bhatia2019bures} and the inequality of \citet{araki1981inequality},
\[
\min_{\bO}\nF{\bZ-\bY\bO}^2\;\le\;\nF{\bS-\bT}^2\;\le\;2\min_{\bO}\nF{\bZ-\bY\bO}^2,
\]
where the minimum is over all $\bO\in\RR^{d\times(n-1)}$ with $\bO\bO\tp=\bI_d$. The loss $\nF{\bS-\bT}^2$ is therefore equivalent to the squared error of the coordinates as estimates of the positions, unlike the squared error of $\bZ\bZ\tp$ (Remark~D.1), and it can be computed without $\bO$.

Let $\Pi$ be a joint distribution of the latent positions $\bZ$, which are defined by the original variables, and the observed data set $\bX$. Among all functions of the data, the expected loss under $\Pi$ is smallest for our estimator, the posterior mean
\begin{equation}\label{eq:targets}
\bS^*(\bX)=\EE(\bT\mid\bX).
\end{equation}
It cannot be computed exactly for a broad distribution $\Pi$, and we approximate it by a neural network with parameters $\theta$ that returns a matrix $\bS_\theta(\bX)$. The network is trained on pairs $(\bZ,\bX)$ drawn from $\Pi$, which we call the training distribution, and $\theta$ is chosen to minimize
\begin{equation}\label{eq:loss}
\EE_{(\bZ,\bX)\sim\Pi}\Bigl\{\frac{w(\bX)}n\nF{\bS_\theta(\bX)-\bT}^2\Bigr\}.
\end{equation}
The weight $w(\bX)>0$ is larger for data sets whose positions can be recovered accurately, because small errors matter for them. Since it depends only on the data, the posterior mean also minimizes \eqref{eq:loss} over all functions of the data. The complete loss function is given in Supplementary~C.3.

\subsection{Training distribution}\label{sec:prior}

Each pair $(\bZ,\bX)$ from $\Pi$ is generated in two steps. The first step generates the original variables
\begin{equation}\label{eq:prior}
x_{ij}^{\circ}=\sqrt{1-s_j}\,f_j(\mathbf{u}_i)+\sqrt{s_j}\,e_{ij},
\end{equation}
where $\mathbf{u}_i$ is a vector of latent factors of observation $i$, $f_j(\mathbf{u}_i)$ is their effect on the mean of variable $j$, and $e_{ij}$ is an error with mean zero whose distribution may depend on $\mathbf{u}_i$. The two terms are scaled such that $s_j\in[0,1]$ is the proportion of noise, that is, $f_j(\mathbf{u}_1),\dots,f_j(\mathbf{u}_n)$ have variance one and $n^{-1}\sum_{i=1}^n\Var(e_{ij}\mid\mathbf{u}_i)=1$. Up to the units and the origins of the variables, all data of the form \eqref{eq:array} with finite variances can be written as in \eqref{eq:prior}, because every value is the sum of its mean given observation $i$ and variable $j$ and the deviation from this mean. The factors can have a continuous distribution, form clusters, or lie on a curve, as in the common latent variable models, and they can affect the mean, the error, or both. The effect on the error can concern the variance, the skewness, the tails, or the dependence between the variables. Since the distribution $P_{ij}$ of every $x_{ij}^{\circ}$ is known in a simulation, \eqref{eq:distance} gives the distances $D_{ii'}$, which determine $\bZ$ and the target $\bT$ (Supplementary~B.3).

The second step generates the observed data set by operations that are common in practice. Each observed value $x_{ij}=r_j(x_{i1}^{\circ},\dots,x_{ip_0}^{\circ})$, $j=1,\dots,p$, is a function of the original values of the same observation, where $r_j$ can be random and can involve statistics of the whole sample, such as quantiles. Examples are the identity, rounding, a division into categories, a count whose mean depends on the variable, and proportions, ratios, and weighted sums of several variables. The second step leaves the latent positions unchanged, so the network learns to recover them without information on how the data were processed.

Since the type of a new data set is unknown, the training distribution does not favor any type. With few exceptions, the alternatives for each component, such as the distribution of the factors or the form of $f_j$, have equal probabilities. Quantities that can differ by orders of magnitude between data sets, such as the number of factors or clusters, have log-uniform distributions (Table~S1). In some of the data sets, the factors affect only one feature, namely the mean, the variance, the skewness, the tails, or the dependence between the variables, with equal probabilities.

\subsection{Network architecture}\label{sec:network}

We derive the operations of the network from the likelihood of a simple model. Consider the factor model $x_{ij}=\mathbf{u}_i\tp\bm\lambda_j+\varepsilon_{ij}$ with independent loadings $\bm\lambda_j\sim N(\mathbf{0},a_j\bI)$ and errors $\varepsilon_{ij}\sim N(0,s_j)$. We fix the factors $\mathbf{u}_i$ and integrate out the loadings. The variables are then independent with $\bx_{\cdot j}\sim N(\mathbf{0},\mathbf{C}_j)$ and $\mathbf{C}_j=a_j\bK+s_j\bI_n$, where the matrix $\bK\in\RR^{n\times n}$ of the inner products $\mathbf{u}_i\tp\mathbf{u}_{i'}$ describes the similarity of the observations. Two similar observations have correlated values, and every variable provides independent information about $\bK$. The unknown parameters are $\bK$, the size $a_j$ of the signal in variable $j$, and the variance $s_j$ of its noise. The leading eigenvectors of $\bK$ give the coordinates.

The likelihood can be increased iteratively, starting from $\bK=\mathbf{0}$. Each iteration updates $\bK$ by a step of projected gradient ascent, which keeps $\bK$ positive semidefinite, and then updates $a_j$ and $s_j$. By Proposition~D.1, the gradient of the log-likelihood in $\bK$ is
\begin{equation}\label{eq:step}
\frac12\sum_{j=1}^pa_j\bigl(\bm\delta_j\bm\delta_j\tp-\mathbf{C}_j^{-1}\bigr),\qquad \bm\delta_j=\mathbf{C}_j^{-1}\bx_{\cdot j}=s_j^{-1}\{\bx_{\cdot j}-a_j\bK\mathbf{C}_j^{-1}\bx_{\cdot j}\}.
\end{equation}
The gradient is computed by three operations. First, each value is compared with the values of the same variable for similar observations, which gives the residual $\bm\delta_j$. Second, each variable receives the weight $a_j$. Third, for each pair of observations, the products of the residuals are summed over the variables and compared with their expected value. In the first iteration, $\bm\delta_j=\bx_{\cdot j}/s_j$, and the sum of the products is $\sum_{j=1}^pa_js_j^{-2}\bx_{\cdot j}\bx_{\cdot j}\tp$. This sum is a weighted version of $\bX\bX\tp=\sum_{j=1}^p\bx_{\cdot j}\bx_{\cdot j}\tp$, from which PCA computes its coordinates. The later iterations add the similarity that the current $\bK$ does not explain.

Similar sums arise for other distributions. Suppose that the distribution of each variable has a parameter, such as the mean, the variance, or the skewness, that varies slightly between the observations with a covariance matrix proportional to $a_j\bK$. By Proposition~D.1(ii), variable $j$ then contributes approximately $a_j\psi_j(x_{ij})\psi_j(x_{i'j})$ to the evidence for the similarity of observations $i$ and $i'$, where the score function $\psi_j$ is the derivative of the log density with respect to this parameter. For standardized normal variables, $\psi_j(x)=x$ if the means vary, as in the first iteration above, and $\psi_j(x)$ is proportional to $x^2-1$ if the variances vary. Since the feature that varies is unknown for a new data set, the network keeps the three operations and learns the functions.

Each layer of the network performs the three operations, which contain one learned function each, namely $\mathbf{g}_{\mathrm e}$ for the values $x_{ij}$, $\mathbf{g}_{\mathrm c}$ for the variables $\bx_{\cdot j}$, and $\mathbf{g}_{\mathrm r}$ for the pairs of observations $(\bx_i,\bx_{i'})$. They are neural networks with one hidden layer, and their inputs follow from the derivation. Layers that correspond to the steps of an algorithm are common in signal processing \citep{monga2021algorithm}, and similar operations are used for protein structures \citep{jumper2021highly}.

Since the order of the observations and variables carries no information, the same function is applied to all values, to all variables, and to all pairs, as in the layers that \citet{hartford2018deep} proposed for matrices with this property. Let $\tilde x_{ij}$ be the value of $x_{ij}$ after variable $j$ has been standardized. The network stores a vector $\mathbf{e}_{ij}$ for each $x_{ij}$, which takes the role of the residual, and a vector $\mathbf{h}_{ii'}$ for each pair of observations, which takes the role of the corresponding element of $\bK$. The sign of a variable is often arbitrary, so the similarities between the observations should not change if $\bx_{\cdot j}$ is multiplied by $-1$, as in PCA. We divide $\mathbf{e}_{ij}$ into an odd function $\mathbf{o}_{ij}$ of $\bx_{\cdot j}$, such as $\psi_j(x)=x$, and an even function $\mathbf{v}_{ij}$, such as $\psi_j(x)=x^2-1$, since the product of two odd or of two even functions does not depend on the sign. They are updated with the odd and the even part of $\mathbf{g}_{\mathrm e}$, respectively (Supplementary~C.1). The vectors $\mathbf{e}_{ij}$ and $\mathbf{h}_{ii'}$ have length $H$, start at zero, and are updated in each layer as follows.

\begin{enumerate}[leftmargin=*,itemsep=2pt]
\item \emph{Values.} As in the first operation, each value is compared with a weighted average,
\begin{equation}\label{eq:entry}
\mathbf{e}_{ij}\leftarrow\mathbf{e}_{ij}+\mathbf{W}\sum_{i'\ne i}\alpha_{ii'}\mathbf{V}\mathbf{e}_{i'j}+\mathbf{g}_{\mathrm e}(\tilde x_{ij},\mathbf{e}_{ij}),\qquad \alpha_{ii'}=\frac{\exp(\bm\beta\tp\mathbf{h}_{ii'})}{\sum_{l\ne i}\exp(\bm\beta\tp\mathbf{h}_{il})},
\end{equation}
where $\bm\beta$, $\mathbf{V}$, and $\mathbf{W}$ are learned, so similar observations can receive larger weights.
\item \emph{Variables.} As in the second operation, each variable receives weights $\mathbf{w}_j=\mathbf{g}_{\mathrm c}(\cdot)>\mathbf{0}$, which take the role of $a_j$. The inputs of $\mathbf{g}_{\mathrm c}$ measure how much of the variable is explained by similar observations and how many near copies it has, so copies receive smaller weights.
\item \emph{Pairs of observations.} As in the third operation, products are summed over the variables,
\begin{equation}\label{eq:K}
K_{ii'}^{(h)}=\frac{\sum_{j=1}^pw_{j}^{(h)}\langle\mathbf{L}_h\mathbf{o}_{ij},\mathbf{R}_h\mathbf{o}_{i'j}\rangle}{\bigl\{\sum_{j=1}^p(w_j^{(h)})^2\bigr\}^{1/2}},\qquad h=1,\dots,H/2,
\end{equation}
where $\mathbf{L}_h$ and $\mathbf{R}_h$ are learned matrices. For $h=H/2+1,\dots,H$, $\mathbf{o}_{ij}$ and $\mathbf{o}_{i'j}$ are replaced with $\mathbf{v}_{ij}$ and $\mathbf{v}_{i'j}$, so odd and even functions are not mixed. The denominator keeps the variance of pure noise constant as $p$ increases, while a weak signal that is present in many variables accumulates. Since score functions have mean zero, the rows and columns of the matrix with the elements $K_{ii'}^{(h)}$ are then centered. With $\mathbf{k}_{ii'}=(K_{ii'}^{(1)},\dots,K_{ii'}^{(H)})\tp$, the update is
\begin{equation}\label{eq:H}
\mathbf{h}_{ii'}\leftarrow\mathbf{h}_{ii'}+\mathbf{g}_{\mathrm r}\Bigl(\mathbf{h}_{ii'},\mathbf{k}_{ii'},\tfrac1{\sqrt n}\sum_{l=1}^n\mathbf{h}_{il}\odot\mathbf{h}_{li'},\mathbf{1}\{i=i'\}\Bigr),
\end{equation}
where $\odot$ is the elementwise product. The update corresponds to the step in \eqref{eq:step}, which increases the similarity of two observations if the sum of the products of their residuals is larger than expected under the current $\bK$. The first two inputs of $\mathbf{g}_{\mathrm r}$ represent the current $\bK$ and this sum. The other two represent $\bK^2$ and $\bI_n$, which are needed for the expected value, because $\mathbf{C}_j^{-1}=(a_j\bK+s_j\bI_n)^{-1}\approx s_j^{-1}\bI_n-a_js_j^{-2}\bK+a_j^2s_j^{-3}\bK^2$ for small $a_j$.
\end{enumerate}

After the last layer, a linear function of $\mathbf{h}_{ii'}$, which is symmetric in $i$ and $i'$ by construction, is centered and divided by $\sqrt n$. This gives a symmetric $n\times n$ matrix with eigenvectors $\hat{\mathbf{v}}_1,\hat{\mathbf{v}}_2,\dots$. Since the eigenvalues are affected by the noise, another learned function $g_{\mathrm a}$ replaces the $k$th eigenvalue by the length $\hat\lambda_k\ge0$ of the $k$th axis. The estimate $\bS_\theta(\bX)=\sum_{k=1}^n\hat\lambda_k\hat{\mathbf{v}}_k\hat{\mathbf{v}}_k\tp$ is positive semidefinite, as is the target $\bT$. Finally, a learned function $g_{\mathrm o}$ computes, for each observation, the expected squared distance between its true and its estimated position. The parameters do not depend on $n$ or $p$, so the network applies to data sets of any size. A data set with more than $1000$ observations is divided into parts that share reference observations, by which the coordinates of the parts are aligned (Supplementary~C.5). The computing time of the coordinates is then linear in $n$ and about $15$ seconds for $10{,}000$ observations of $100$ variables on a graphics card (Table~S5).

\subsection{Coordinates, number of dimensions, and visualization}\label{sec:coordinates}

PLACE returns two outputs computed from $\bS_\theta(\bX)$ (Figure~S1). The first output is the matrix $(\hat\lambda_1\hat{\mathbf{v}}_1,\dots,\hat\lambda_d\hat{\mathbf{v}}_d)$ of the $d$-dimensional coordinates, ordered such that $\hat\lambda_1\ge\dots\ge\hat\lambda_n$. For $d=n$, its $i$th row $\hat{\bz}_i$ is the estimated position of observation $i$. The coordinates approximately preserve the distances between the latent positions and are used for regression, clustering, and comparisons of distances.

We choose the number of dimensions $d$ from the proportion of the position that is recovered by the first $d$ coordinates, which is $1-\nF{\sum_{k=1}^d\hat\lambda_k\hat{\mathbf{v}}_k\hat{\mathbf{v}}_k\tp-\bT}^2/n$, where $n=\nF{\bT}^2$. Since $\bT$ is unknown for real data, PLACE estimates this proportion by
\begin{equation}\label{eq:curve}
R^2(d)=\frac1n\sum_{k=1}^d\hat\lambda_k^2.
\end{equation}
By \cref{thm:optimal}(ii), $R^2(d)$ is the conditional expectation of this proportion given the data if $\bS_\theta(\bX)$ is the exact posterior mean. We suggest the largest $d$ with $R^2(d)-R^2(d-1)\ge0.01$, so each coordinate recovers at least $1\%$ of the position. The final value $R^2(n)$ shows how much of the position can be recovered from the data. For the exact posterior mean, it is less than one unless the data determine the position, whereas the proportion of variance explained by all principal components is always one. If the noise is strong, the suggested number can be smaller than the number of dimensions of the true positions.

The second output is a visualization, which aims to preserve the neighborhoods in the estimated positions $\hat{\bz}_1,\dots,\hat{\bz}_n$ rather than all distances. It minimizes the objective function of t-SNE for these positions, where the neighbor probabilities are averaged over the perplexities $2,4,8,\dots$ up to $n/2$ \citep{lee2015multi}, because the appropriate perplexity is unknown (Supplementary~C.4). In the tables and figures, PLACE denotes the coordinates, and PLACE (visual) denotes the visualization.

PLACE also reports how reliable each estimated position is. Let $\mathbf{T}_i$ and $\mathbf{S}_i^*$ be the $i$th rows of $\bT$ and $\bS^*(\bX)$. Since $\norm{\mathbf{T}_i}=\norm{\bz_i}$, the expected squared error of the estimated position of observation $i$ is
\begin{equation}\label{eq:observation}
e_i(\bX)=\EE\bigl(\norm{\mathbf{T}_i-\mathbf{S}_i^*}^2\mid\bX\bigr)=\EE\bigl(\norm{\bz_i}^2\mid\bX\bigr)-\norm{\mathbf{S}_i^*}^2,
\end{equation}
and the average of $e_1(\bX),\dots,e_n(\bX)$ is $1-R^2(n)$ for the exact posterior mean. The network returns an estimate of $e_i(\bX)$. If it is large, the data do not determine the position of observation $i$ precisely, and its location in the visualization should not be interpreted.
\section{Theoretical Properties}\label{sec:theory}

\subsection{Existence and identifiability of the latent position}\label{sec:identification}

By the following theorem, the latent position is well defined and can be estimated consistently without a model for the distributions.

\begin{theorem}\label{thm:position}
Suppose that $\bX^{\circ}$ consists of the first $n$ rows and $p_0$ columns of an infinite array whose distribution does not change when its rows or its columns are permuted.\\
(i) The array has the representation \eqref{eq:array}. The function $f$ is not unique, but the distributions $P_{ij}$ defined in \cref{sec:position} are almost surely the same for every representation of the array.\\
(ii) If the second moments are finite, there is a matrix $\bZ_0\in\RR^{n\times(n-1)}$ whose rows sum to zero and satisfy \eqref{eq:position}, and any two such matrices differ by an orthogonal transformation.\\
(iii) There is an estimator $\hat\bZ_0\in\RR^{n\times(n-1)}$ of $\bZ_0$, computed from $\bX^{\circ}$ alone, that is consistent for every such array with finite second moments. As $n,p_0\to\infty$, its rows $\hat\bz_{01},\dots,\hat\bz_{0n}$ satisfy
\[
\max_{i\neq i'}\EE\bigl|\norm{\hat\bz_{0i}-\hat\bz_{0i'}}-D_{ii'}\bigr|\to0\qquad\text{and}\qquad\frac1n\EE\min_{\bO}\nF{\hat\bZ_0-\bZ_0\bO}^2\to0,
\]
where the minimum is over all orthogonal matrices. If $\PP\{W_2(P_{11},P_{21})>0\mid f\}>0$ almost surely, the second statement also holds for the latent positions $\bZ=\sqrt n\,\bZ_0/\nF{\bZ_0}$ and their estimator $\hat\bZ=\sqrt n\,\hat\bZ_0/\nF{\hat\bZ_0}$, where $\hat\bZ=\mathbf{0}$ if $\hat\bZ_0=\mathbf{0}$.
\end{theorem}

The first statement of part (i) is the Aldous--Hoover theorem. By the second statement and part (ii), the latent positions are identifiable up to a rotation and reflection. They can be estimated consistently although each $P_{ij}$ yields only one value. For every number $t$, the matrix of the distribution functions of the $P_{ij}$ at $t$ is the conditional mean of the matrix of the indicators $\mathbf{1}(x_{ij}^{\circ}\le t)$, and it can be estimated by truncating the singular values of the latter. The quantile functions and the distances follow from these estimates. The condition in the last statement excludes the case that all observations have the same distributions.

Similar consistency results exist for networks \citep{chatterjee2015matrix,lei2021network} and nonlinear factor models with additive noise \citep{whiteley2026statistical}. The latent factors in nonlinear factor models are not identifiable, since every one-to-one transformation of them can be absorbed by the functions $f_j$. \cref{thm:position} concerns the original variables. If their processing is unknown, different original variables can lead to the same observed data, and the posterior mean is an average over these possibilities.

We now explain why the distances in \eqref{eq:distance} are squared. In factor analysis, $P_{ij}$ and $P_{i'j}$ differ only in their means, so $D_{ii'}$ compares their scaled means, which without the constants $\mu_j$ are $\mathbf{a}_i=(a_{i1},\dots,a_{ip_0})\tp$ with $a_{ij}=\bm\lambda_j\tp\mathbf{u}_i/v_j^{1/2}$, where $a_{ij}=0$ if $v_j=0$. With $q$ factors, $\mathbf{a}_1,\dots,\mathbf{a}_n$ lie in a subspace of dimension at most $q$, and the positions should have at most $q$ dimensions. By the following proposition, this fails in general if $D_{ii'}$ is replaced by another distance $D(\mathbf{a}_i,\mathbf{a}_{i'})$ that does not depend on the units or order of the variables.

\begin{proposition}\label{prop:squares}
Let $D(\mathbf{a},\mathbf{b})$ be a distance between vectors $\mathbf{a},\mathbf{b}\in\RR^{p_0}$ that is continuous and does not change when a constant is added to a variable, when a variable is multiplied by $-1$, or when the variables are reordered. The following two statements are equivalent.\\
(i) For all $n$ and $q$, if $\mathbf{a}_1,\dots,\mathbf{a}_n\in\RR^{p_0}$ lie in a linear subspace of dimension at most $q$, there are points $\by_1,\dots,\by_n\in\RR^q$ such that $\norm{\by_i-\by_{i'}}=D(\mathbf{a}_i,\mathbf{a}_{i'})$ for all $i$ and $i'$.\\
(ii) There is a constant $c>0$ such that $D(\mathbf{a},\mathbf{b})=c\{p_0^{-1}\sum_{j=1}^{p_0}(a_j-b_j)^2\}^{1/2}$ for all $\mathbf{a},\mathbf{b}$.
\end{proposition}

The distance in (ii) is $D_{ii'}$ in \eqref{eq:distance} up to the constant $c$, which does not affect the rescaled positions.

\subsection{Optimality of the posterior mean}\label{sec:targettheory}

By \cref{sec:target}, the $d$ coordinates of any method correspond to an estimator $\bS(\bX)$ of $\bT$ whose rank is at most $d$. The following theorem shows that the posterior mean $\bS^*(\bX)$ in \eqref{eq:targets} minimizes the expected squared error among all estimators, and that its first $d$ axes give the minimizer among those of rank at most $d$.

\begin{theorem}\label{thm:optimal}
Suppose that $(\bZ,\bX)$ is drawn from $\Pi$.\\
(i) For every estimator $\bS(\bX)\in\RR^{n\times n}$ of $\bT$,
\[
\EE\nF{\bS(\bX)-\bT}^2=\EE\nF{\bS^*(\bX)-\bT}^2+\EE\nF{\bS(\bX)-\bS^*(\bX)}^2 .
\]
(ii) Let $\lambda_1\ge\dots\ge\lambda_n\ge0$ be the eigenvalues of $\bS^*(\bX)$, and let $\bS_d^*(\bX)$ be the matrix that retains the $d$ largest eigenvalues and their eigenvectors. Then $\EE\nF{\bS_d^*(\bX)-\bT}^2\le\EE\nF{\bS(\bX)-\bT}^2$ for every estimator $\bS(\bX)$ whose rank is at most $d$ for all $\bX$, and, if $\nF{\bT}^2=n$,
\[
1-\tfrac1n\EE\bigl(\nF{\bS_d^*(\bX)-\bT}^2\mid\bX\bigr)=\frac1n\sum_{k=1}^d\lambda_k^2 .
\]
\end{theorem}

The proportion of the position that $\bS_d^*(\bX)$ is expected to recover is the curve $R^2(d)$ in \eqref{eq:curve} with $\hat\lambda_k$ replaced by $\lambda_k$, which is computed from the data alone. If the data contain no information about the position, the final value $R^2(n)$ is close to zero unless the number of dimensions of the positions is comparable to $n$ (Remark~D.2). These results hold whether or not the variables have been processed. If there is an estimator computed from $\bX$ whose average error converges to zero as the numbers of observations and variables increase, the same is true for the posterior mean, because its error is not larger. For example, such an estimator exists if the original variables are observed and $\Pi$ is the distribution of an array that satisfies the conditions of \cref{thm:position}(iii).

\subsection{Invariance and the choice of a distance}\label{sec:invariance}

By the construction in \cref{sec:network}, $\bS_\theta(\bX)$ does not change when variables are multiplied by nonzero constants, shifted, or reordered. If the variables are not standardized, the output of methods based on the Euclidean distance, such as PCA and t-SNE with its default distance, does not change when $\bX$ is replaced by $\bX\mathbf{R}$ for an orthogonal matrix $\mathbf{R}$. By the following theorem, a method with both types of invariance loses all information when $p\ge n-1$.

\begin{theorem}\label{thm:dichotomy}
Let $p\ge n-1$, let $\mathbf{1}$ be a vector of ones, and suppose that $\bS(\bX\mathbf{A}+\mathbf{1}\mathbf{b}\tp)=\bS(\bX)$ for all $\mathbf{b}\in\RR^p$ and every $\mathbf{A}$ that is a permutation matrix or a diagonal matrix with positive diagonal elements. If $\bS(\bX\mathbf{M})=\bS(\bX)$ also holds for one nonsingular matrix $\mathbf{M}$ that is not the product of a diagonal and a permutation matrix, such as a rotation that mixes two variables, then $\bS$ takes the same value for all data sets whose centered version has rank $n-1$. If, in addition, $\bS(\bm\Gamma\bX)=\bm\Gamma\bS(\bX)\bm\Gamma\tp$ for all permutation matrices $\bm\Gamma$, this value is $\alpha\bI_n+\beta\mathbf{1}\mathbf{1}\tp$ for some $\alpha,\beta\in\RR$, so all distances between observations are equal.
\end{theorem}

When the number of variables is large, one of the two types of invariance has to be given up. PLACE is invariant to the units, which has a cost only if the units contain information about the positions (Theorem~D.1). A method that is invariant to rotations and shifts is a function of the pairwise Euclidean distances, because two data sets with the same distances differ only by such a transformation. We now examine how much information is lost when a method uses only the distances $\sum_{j=1}^p\Delta(x_{ij},x_{i'j})$ for a symmetric function $\Delta$ chosen in advance, such as $(x-y)^2$ (Euclidean) or $|x-y|$ (Manhattan).

Consider two groups that differ slightly in one feature of the variables, such as the mean or the variance. Let $g_i\in\{-1,1\}$ be the group of observation $i$ and $c_j\in\{-1,1\}$ the direction of the difference in variable $j$, which are independent and take both values with probability $1/2$. Given these, the $x_{ij}$ are independent with densities $p(x;\delta g_ic_j)$, where $\delta>0$ is the size of the difference. As in \cref{sec:network}, the feature is described by the score function $\psi$, which is the derivative of $\log p(x;\nu)$ with respect to $\nu$ at zero, where $\nu$ is scaled such that $\psi$ has variance one. For normal data, for example, $\psi(x)=x$ for the mean and $\psi(x)=(x^2-1)/\sqrt2$ for the variance. Let $X$ and $Y$ be independent with density $p(x;0)$, and let $\tilde\Delta(X,Y)=\Delta(X,Y)-\EE\{\Delta(X,Y)\mid X\}-\EE\{\Delta(X,Y)\mid Y\}+\EE\Delta(X,Y)$ be the centered distance. We define the efficiency of $\Delta$ for the feature $\psi$ by
\begin{equation}\label{eq:efficiency}
e(\Delta,\psi)=\frac{\bigl[\EE\{\tilde\Delta(X,Y)\psi(X)\psi(Y)\}\bigr]^2}{\EE\{\tilde\Delta(X,Y)^2\}}.
\end{equation}
This is the squared correlation between the centered distance and $\psi(X)\psi(Y)$, the evidence that one variable provides for the similarity of two observations (\cref{sec:network}).

\begin{theorem}\label{thm:distance}
Suppose that the conditions in Supplementary~D.5 hold. (i) Let $n\ge2$ be fixed, and let $p\to\infty$ and $\delta\to0$ such that $\delta^4p$ converges to a positive constant. Then the smallest error $\EE\nF{\bS-\bT}^2$ of all estimators $\bS$ that depend on the data only through the distances $\sum_j\Delta(x_{ij},x_{i'j})$, $i<i'$, is asymptotically at least as large as the error of the posterior mean when only $e(\Delta,\psi)p$ of the variables are observed.\\
(ii) If $\psi_1(X),\psi_2(X),\dots$ are standardized and uncorrelated, then $\sum_{k=1}^\infty e(\Delta,\psi_k)\le1$.
\end{theorem}

The proof compares two normal limits. The data are asymptotically equivalent to the sums $p^{-1/2}\sum_j\psi(x_{ij})\psi(x_{i'j})$, $i<i'$, which in the limit have variance one and mean $\delta^2\sqrt p$ if observations $i$ and $i'$ are in the same group and $-\delta^2\sqrt p$ if they are in different groups. If the products of the scores are replaced with the centered distances, the ratio of the mean to the standard deviation is multiplied by at most $e(\Delta,\psi)^{1/2}$, as if only $e(\Delta,\psi)p$ of the variables were observed. By part (ii), a distance that is efficient for one feature is inefficient for all features that are uncorrelated with it. For normal data, the Euclidean distance has efficiency $1$ for the mean and $0$ for the variance, and the Manhattan distance has efficiency $0.79$ and $0.05$, respectively. If the variances differ slightly, the Euclidean distance therefore loses all information in the limit, and the Manhattan distance requires at least $20$ times as many variables as the posterior mean to reach the same error. Unless $n$ is small, the efficiencies hardly change if the variables are standardized (Remark~D.3). The theorem applies to PCA, MDS, t-SNE, UMAP, and all other methods based on one such distance, and to every combination of outputs for the same distance. It does not apply to PLACE, whose network adapts its functions of the $x_{ij}$ to the data.

Variables that are computed from the others add no information about the latent positions but can change the output of all methods based on a distance.

\begin{proposition}\label{prop:computed}
(i) Let $\bX'=r(\bX,\mathbf{U})$ for a measurable function $r$ and a random element $\mathbf{U}$ that is independent of $(\bZ,\bX)$. Then $\EE(\bT\mid\bX,\bX')=\EE(\bT\mid\bX)$ almost surely.\\
(ii) Let $\bx'\in\RR^n$ be a variable for which the distances $|x_i'-x_{i'}'|$, $i<i'$, are all different, and let $\bX_m=[\bX,\bx',\dots,\bx']$ contain $m$ copies of it. As $m\to\infty$, the neighbor probabilities of t-SNE with the Euclidean distance for $\bX_m$ converge to those for $\bx'$ alone for every perplexity in $(1,n-1)$, and the first principal component scores of $\bX_m$, divided by $\sqrt m$, converge to the centered $\bx'$ up to sign.
\end{proposition}

By part (ii), a single variable that is repeated sufficiently often dominates the neighbor probabilities of t-SNE and the leading principal component, even if it only consists of noise. The posterior mean does not change when variables are added that are known to be computed from the others. In practice, it is not known which variables were computed, but the network learns to recognize them from the training data sets, and adding them changes its output much less than that of other methods (\cref{sec:computed,sec:stability}).

\subsection{Accuracy for several types of signals}\label{sec:mixture}

By \cref{thm:distance}, a single distance cannot be efficient for two uncorrelated features, and we now show that the posterior mean $\bS^*$ in \eqref{eq:targets} can. Suppose that the two groups in \cref{sec:invariance} differ either in the feature $\psi_1$, such as the mean, or in the feature $\psi_2$, such as the variance, and that it is unknown in which. We consider the training distribution $\Pi$ in which both cases have probability $1/2$ and the difference has the size $\delta$. If the groups differ in the feature $\psi_k$, let $\operatorname{MSE}_k$ be the limit of the error $\EE\nF{\bS^*-\bT}^2$, and let $\operatorname{MSE}_k^*$ be the limit of the error of the posterior mean that is computed with $k$ known. Let $\operatorname{MSE}_k^\Delta$ be the lower limit of the smallest error of all estimators that depend on the data only through the distances $\sum_j\Delta(x_{ij},x_{i'j})$, $i<i'$.

\begin{theorem}\label{thm:adaptive}
Suppose that the density $p(\cdot\,;0)$ is the same for both features, that $\psi_1(X)$ and $\psi_2(X)$ are uncorrelated, and that the conditions in Supplementary~D.5 hold for both features and for $\Delta$. Let $n\ge3$ be fixed, and let $p\to\infty$ and $\delta\to0$ such that $\delta^2p^{1/2}\to s>0$.\\
(i) For every $s$, $\max_k\operatorname{MSE}_k<\max_k\operatorname{MSE}_k^\Delta$.\\
(ii) If $n\ge5$ and $s\to\infty$, then $\operatorname{MSE}_k/\operatorname{MSE}_k^*\to1$ for $k=1,2$, whereas $\operatorname{MSE}_k^\Delta/\operatorname{MSE}_k^*\to\infty$ for at least one $k$.
\end{theorem}

By part (i), the larger of the two errors of $\bS^*$ is smaller than for every method based on a single distance, however weak the signal is. By part (ii), $\bS^*$ is as accurate for a strong signal as if it were known in which feature the groups differ. For example, let $n=8$ and $s=0.7$, and let the distribution of $x_{ij}$ be $N(\nu,1)$ or $N(0,e^{\sqrt2\,\nu})$ with $\nu=\delta g_ic_j$. The limiting error of $\bS^*$ is then $1.76$, compared with $1.59$ if it is known whether the means or the variances differ. With a single distance, the error is at least $3.91$ in one of the two cases. Results for more than two features are given in Supplementary~D.8. In our simulations, the AUC of PLACE is $0.97$ both when the means of $100$ variables differ by $0.33$ standard deviations and when their variances differ by a factor of $1.63$, whereas every other method has an AUC of at most $0.62$ in one of the two cases (\cref{sec:features}).

For a general training distribution, let $\Pi=\sum_{k=1}^K\pi_k\Pi_k$ be a mixture of $K$ types of data sets, where type $k$ has probability $\pi_k>0$ and distribution $\Pi_k$. Let $\EE_k$ denote the expectation under $\Pi_k$, $\bS_k^*$ the posterior mean of $\bT$ if the type is known to be $k$, and $\pi_k(\bX)$ the posterior probability of type $k$. By Supplementary~D.9, the loss of accuracy that results from not knowing the type satisfies
\begin{equation}\label{eq:mixture}
\EE_k\nF{\bS^*(\bX)-\bT}^2-\EE_k\nF{\bS_k^*(\bX)-\bT}^2\;\le\;\sum_{l\ne k}\EE_k\bigl\{\pi_l(\bX)\nF{\bS_l^*(\bX)-\bS_k^*(\bX)}^2\bigr\}.
\end{equation}
Type $l$ contributes little if the data distinguish it from type $k$ or if the two types have similar posterior means. Adding such a type costs little accuracy for type $k$, and there is no such guarantee for a type that is missing. We therefore use a broad training distribution. The loss function \eqref{eq:loss} averages over the types with weights $\pi_k$, and the network may be less accurate for rare types, which motivates the equal probabilities in \cref{sec:prior}.
\section{Simulation Studies}\label{sec:simulation}

We examine how accurately the trained network approximates the posterior mean and compare PLACE with existing methods on newly simulated data sets with known positions.

\subsection{Implementation and competing methods}\label{sec:implementation}

The network has $L=6$ layers and 389{,}518 parameters. We trained it on about $2.6$ million simulated data sets with $24$ to $1000$ observations and $6$ to $30{,}000$ variables for about $7$ hours on one graphics card (Table~S6 and Figure~S2). Unless the visualization is mentioned, the results for PLACE refer to its coordinates with the suggested number of dimensions.

We compare PLACE with PCA, MDS, t-SNE, UMAP, the kernel-spectral embedding \citep{ding2023learning}, and the meta-visualization \citep{ma2023spectral}, which are applied to the standardized variables. We select the number of principal components by parallel analysis \citep{horn1965rationale,buja1992remarks}. Since classical MDS based on the Euclidean distance is equivalent to PCA, we use the Manhattan distance for MDS. We apply t-SNE and UMAP to the first $50$ principal components (to all of them if there are fewer), since a preliminary PCA is common to suppress noise \citep{vandermaaten2008visualizing}, and also with the Manhattan distance to all variables. The other tuning parameters have their default values. As a benchmark, an infeasible oracle that knows the true positions selects the most accurate among $54$ versions of these methods with different tuning parameters (Table~S7). Twelve further methods, including PHATE, robust PCA \citep{candes2011robust}, sparse PCA \citep{zou2006sparse}, LocalMAP \citep{wang2025dimension}, and SPASE \citep{hu2026adaptive}, are considered in Supplementary~E.5.

\subsection{Accuracy of the trained network}\label{sec:coverage}

If the network were exact, the reported proportion $R^2(n)$ would agree on average with the proportion $1-\nF{\bS_\theta-\bT}^2/n$ that is actually recovered. For new data sets from the training distribution, the averages differ by at most 0.07 for each of eight combinations of $n$ and $p$ (Table~S8). For the mechanisms in \cref{sec:mechanisms}, they differ by at most 0.05 if $p=100$ and by at most 0.13 if $p=500$. PLACE also reports the expected error of the estimated position of each observation in \eqref{eq:observation}, which PCA, t-SNE, and UMAP do not provide. We divide the observations of the mechanisms into $10$ groups by the reported error. The average actual error increases from 0.009 in the first group to 0.44 in the last group and is close to the average reported error in every group (Figure~S3). If the model of the data and its parameters are known, the posterior mean can be estimated by simulation. Figure~S4 shows that the error of PLACE, which does not know the model, is close to that of this estimate. For factor models, it is larger by at most $0.08$. For two groups that differ in the means, the variances, or the skewness, PLACE reaches an error of $0.5$ if the difference is about $1.1$ to $1.3$ times as large. The suggested number of dimensions is examined in Supplementary~E.3.

\subsection{Recovery of the latent positions}\label{sec:mechanisms}

We consider $21$ mechanisms that represent situations in practice, such as local responses of sensors, compositional data, or causal dependence among the variables (Supplementary~E.4). In the last three, the factors affect only the variance, the skewness, or the tails. For each mechanism, we generate $20$ data sets with $200$ observations and $100$ variables. The accuracy is the proportion of the $20$ nearest neighbors in the latent positions that are among the $20$ nearest in the output.

\begin{table}[!htbp]
\centering\spacingset{1}
\caption{Proportion of the $20$ nearest neighbors in the latent positions that are recovered for $21$ mechanisms with $p=100$ variables, averaged over $20$ data sets. Euc.\ and Man.\ denote the Euclidean and the Manhattan distance, KSE is the kernel-spectral embedding, and Meta is the meta-visualization. The largest value among the feasible methods is in bold. Light gray, dark gray, and red cells are at least $0.1$, $0.2$, and $0.3$ below it. The standard errors for the mechanisms are at most 0.06.}\label{tab:mechanisms}
\scriptsize
\setlength{\tabcolsep}{2.6pt}
\begin{tabular}{lccccccccccc}
\toprule
 & \multicolumn{2}{c}{Several dimensions} & \multicolumn{8}{c}{Two dimensions} & \\
\cmidrule(lr){2-3}\cmidrule(lr){4-11}
 & & & MDS & \multicolumn{2}{c}{t-SNE} & \multicolumn{2}{c}{UMAP} & & & PLACE & Oracle\\
\cmidrule(lr){5-6}\cmidrule(lr){7-8}
Mechanism & PCA & PLACE & Man. & Euc. & Man. & Euc. & Man. & KSE & Meta & (visual) & (infeasible)\\
\midrule
\multicolumn{12}{l}{\emph{Covered by the training distribution}}\\
Few informative variables & \cellcolor{red!25}0.28 & \textbf{0.60} & \cellcolor{red!25}0.27 & \cellcolor{red!25}0.17 & \cellcolor{red!25}0.20 & \cellcolor{red!25}0.17 & \cellcolor{red!25}0.20 & \cellcolor{red!25}0.28 & \cellcolor{red!25}0.23 & 0.56 & 0.30\\
Outliers & \cellcolor{gray!12}0.57 & \textbf{0.75} & \cellcolor{gray!12}0.62 & \cellcolor{red!25}0.39 & \cellcolor{gray!12}0.58 & \cellcolor{red!25}0.44 & \cellcolor{gray!12}0.57 & \cellcolor{red!25}0.45 & \cellcolor{red!25}0.43 & 0.68 & 0.68\\
Compositional data & \cellcolor{gray!12}0.72 & \textbf{0.83} & \cellcolor{gray!12}0.73 & \cellcolor{gray!26}0.63 & \cellcolor{gray!12}0.69 & \cellcolor{gray!26}0.61 & \cellcolor{gray!12}0.67 & \cellcolor{gray!12}0.65 & \cellcolor{gray!26}0.63 & 0.77 & 0.75\\
Noise shared by groups of variables & 0.78 & \textbf{0.83} & \cellcolor{red!25}0.46 & \cellcolor{red!25}0.49 & \cellcolor{red!25}0.49 & \cellcolor{red!25}0.48 & \cellcolor{red!25}0.47 & \cellcolor{red!25}0.43 & \cellcolor{red!25}0.44 & \cellcolor{red!25}0.43 & 0.84\\
Local responses & 0.75 & \textbf{0.79} & \cellcolor{gray!26}0.59 & 0.72 & 0.70 & 0.71 & \cellcolor{gray!12}0.69 & \cellcolor{gray!12}0.62 & \cellcolor{gray!12}0.69 & 0.75 & 0.75\\
Two scales & 0.85 & \textbf{0.89} & \cellcolor{red!25}0.44 & 0.85 & 0.83 & 0.84 & 0.83 & \cellcolor{red!25}0.42 & \cellcolor{gray!12}0.75 & 0.86 & 0.85\\
Rapidly varying responses & 0.86 & \textbf{0.88} & \cellcolor{red!25}0.55 & 0.82 & 0.82 & 0.80 & 0.79 & \cellcolor{gray!26}0.59 & \cellcolor{gray!12}0.76 & 0.79 & 0.86\\
Categorical variables & 0.48 & \textbf{0.53} & 0.52 & \cellcolor{gray!12}0.41 & \cellcolor{gray!12}0.43 & \cellcolor{gray!12}0.41 & \cellcolor{gray!12}0.42 & 0.51 & 0.46 & 0.52 & 0.53\\
Random walk & 0.78 & \textbf{0.79} & \cellcolor{gray!12}0.65 & 0.71 & 0.71 & 0.71 & 0.70 & \cellcolor{gray!12}0.66 & 0.71 & 0.76 & 0.78\\
Missing values & 0.72 & \textbf{0.73} & 0.66 & \cellcolor{gray!12}0.59 & \cellcolor{gray!12}0.57 & \cellcolor{gray!12}0.56 & \cellcolor{gray!12}0.55 & 0.64 & \cellcolor{gray!12}0.63 & 0.68 & 0.72\\
Linear, little noise & \textbf{0.91} & \textbf{0.91} & \cellcolor{gray!12}0.80 & \cellcolor{gray!12}0.80 & \cellcolor{gray!12}0.79 & \cellcolor{gray!12}0.77 & \cellcolor{gray!12}0.76 & \cellcolor{gray!12}0.72 & \cellcolor{gray!12}0.73 & \cellcolor{gray!12}0.79 & 0.91\\
Linear, much noise & \textbf{0.47} & \textbf{0.47} & 0.42 & \cellcolor{gray!12}0.34 & \cellcolor{gray!12}0.33 & \cellcolor{gray!12}0.34 & \cellcolor{gray!12}0.33 & 0.43 & 0.40 & 0.45 & 0.47\\
Rare groups & \textbf{0.62} & 0.61 & \cellcolor{gray!26}0.42 & \cellcolor{gray!12}0.44 & \cellcolor{gray!12}0.43 & \cellcolor{gray!12}0.45 & \cellcolor{gray!12}0.44 & \cellcolor{gray!12}0.50 & \cellcolor{gray!12}0.46 & \cellcolor{gray!12}0.51 & 0.62\\
\addlinespace[1.5pt]
Average & 0.68 & \textbf{0.74} & \cellcolor{gray!12}0.55 & \cellcolor{gray!12}0.57 & \cellcolor{gray!12}0.58 & \cellcolor{gray!12}0.56 & \cellcolor{gray!12}0.57 & \cellcolor{gray!26}0.53 & \cellcolor{gray!12}0.56 & 0.66 & 0.70\\
\addlinespace[3pt]
\multicolumn{12}{l}{\emph{Not covered by the training distribution}}\\
Heavy-tailed noise & \cellcolor{gray!12}0.61 & \textbf{0.78} & \cellcolor{gray!12}0.65 & \cellcolor{red!25}0.47 & \cellcolor{gray!12}0.64 & \cellcolor{red!25}0.48 & \cellcolor{gray!12}0.62 & \cellcolor{red!25}0.46 & \cellcolor{gray!26}0.50 & 0.70 & 0.71\\
Causal dependence among variables & 0.69 & \textbf{0.75} & \cellcolor{gray!26}0.49 & \cellcolor{gray!12}0.60 & \cellcolor{gray!12}0.60 & \cellcolor{gray!12}0.58 & \cellcolor{gray!12}0.58 & \cellcolor{gray!26}0.47 & \cellcolor{gray!26}0.54 & \cellcolor{gray!12}0.57 & 0.73\\
Rotating object & 0.94 & \textbf{0.95} & \cellcolor{red!25}0.51 & 0.93 & 0.92 & 0.88 & 0.88 & \cellcolor{red!25}0.57 & \cellcolor{gray!12}0.84 & 0.92 & 0.94\\
Products of factors & \textbf{0.73} & \textbf{0.73} & \cellcolor{gray!26}0.45 & \cellcolor{gray!26}0.49 & \cellcolor{gray!26}0.49 & \cellcolor{gray!26}0.50 & \cellcolor{gray!26}0.49 & \cellcolor{red!25}0.41 & \cellcolor{gray!26}0.47 & \cellcolor{gray!26}0.49 & 0.73\\
Observation-specific scale & \textbf{0.88} & \textbf{0.88} & \cellcolor{gray!12}0.71 & \cellcolor{gray!12}0.71 & \cellcolor{gray!12}0.72 & \cellcolor{gray!26}0.67 & \cellcolor{gray!26}0.67 & \cellcolor{red!25}0.58 & \cellcolor{gray!26}0.65 & \cellcolor{gray!12}0.71 & 0.88\\
\addlinespace[1.5pt]
Average & 0.77 & \textbf{0.82} & \cellcolor{gray!26}0.56 & \cellcolor{gray!12}0.64 & \cellcolor{gray!12}0.67 & \cellcolor{gray!26}0.62 & \cellcolor{gray!12}0.65 & \cellcolor{red!25}0.50 & \cellcolor{gray!26}0.60 & \cellcolor{gray!12}0.68 & 0.80\\
\addlinespace[3pt]
\multicolumn{12}{l}{\emph{Factors that affect only one feature other than the mean}}\\
Only the variance & \cellcolor{red!25}0.10 & \textbf{0.43} & \cellcolor{gray!26}0.19 & \cellcolor{red!25}0.12 & \cellcolor{red!25}0.13 & \cellcolor{red!25}0.11 & \cellcolor{red!25}0.12 & \cellcolor{red!25}0.10 & \cellcolor{red!25}0.11 & 0.41 & 0.19\\
Only the skewness & \cellcolor{red!25}0.10 & \textbf{0.42} & \cellcolor{gray!26}0.14 & \cellcolor{red!25}0.10 & \cellcolor{gray!26}0.13 & \cellcolor{red!25}0.10 & \cellcolor{red!25}0.12 & \cellcolor{red!25}0.10 & \cellcolor{red!25}0.10 & 0.41 & 0.14\\
Only the tails & \cellcolor{red!25}0.10 & \textbf{0.41} & \cellcolor{red!25}0.11 & \cellcolor{red!25}0.10 & \cellcolor{red!25}0.11 & \cellcolor{red!25}0.10 & \cellcolor{red!25}0.11 & \cellcolor{red!25}0.10 & \cellcolor{red!25}0.10 & 0.40 & 0.12\\
\addlinespace[1.5pt]
Average & \cellcolor{red!25}0.10 & \textbf{0.42} & \cellcolor{gray!26}0.14 & \cellcolor{red!25}0.11 & \cellcolor{gray!26}0.13 & \cellcolor{red!25}0.10 & \cellcolor{red!25}0.12 & \cellcolor{red!25}0.10 & \cellcolor{red!25}0.10 & 0.41 & 0.15\\
\bottomrule
\end{tabular}
\end{table}

From \cref{tab:mechanisms}, we see that PLACE is the most accurate feasible method or within 0.02 of it for every mechanism, whereas each of the other methods falls short by more than $0.3$ for at least one mechanism. The average proportion of recovered neighbors is 0.711 for PLACE, 0.617 for PCA, and at most 0.540 for the other methods, and PLACE exceeds the infeasible oracle, whose average is 0.644. The gain is largest for few informative variables, outliers, heavy-tailed noise, and the last three mechanisms. For these three, PLACE recovers between 0.41 and 0.43 of the neighbors and the existing methods at most 0.19, where random guessing gives $0.10$. If the feature were known, PCA could be applied to a suitable function of each variable, such as its absolute value for the variance. This recovers 0.42, 0.37, and 0.37 for the three mechanisms (Supplementary~E.5), so PLACE is at least as accurate without this knowledge. The average gain over PCA is similar for the mechanisms that are covered by the training distribution and for the five that are not. When the $12$ further methods in Table~S9 are included, PLACE is still the most accurate method or within 0.02 of it for every mechanism. The conclusions are similar for $p=500$ variables, where the averages are 0.820 for PLACE, 0.728 for PCA, and 0.767 for the oracle. Figure~S5 illustrates the recovery for latent positions that form a word.

\subsection{Differences in a single feature}\label{sec:features}

\begin{figure}[!htbp]
\centering\spacingset{1}
\includegraphics[width=\textwidth]{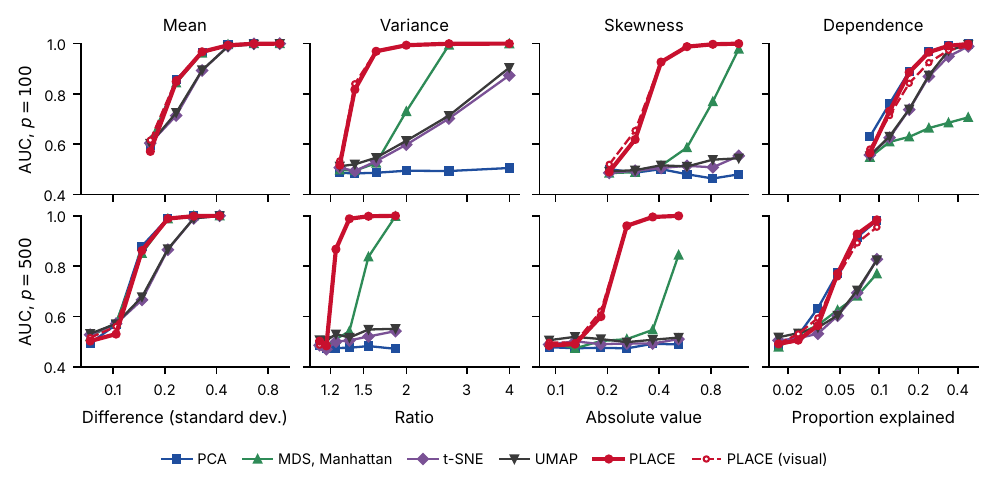}
\caption{AUC for two groups that differ in a single feature, averaged over $40$ data sets, as a function of the size of the difference in every variable. t-SNE and UMAP are based on the Euclidean distance.}\label{fig:signals}
\end{figure}

\cref{fig:signals} shows which features of a distribution each method detects. Two groups differ only in the mean, the variance, the skewness, or the dependence among the variables (Supplementary~E.6), and the accuracy is measured by the AUC as in \cref{fig:third}. PLACE, which does not know the type of the difference, detects all four types. For the means and the dependence, its accuracy is similar to that of PCA, which does not detect the other two types. For the variance and the skewness, PLACE detects differences that are much smaller than those required by the other methods. When the variances of $100$ variables differ by a factor of $1.6$, the average AUC is 0.97 for PLACE and at most 0.62 for the other methods. When the skewness is $\pm0.41$, the values are 0.93 and 0.56. This agrees with \cref{sec:theory}, where the posterior mean is accurate for several types of signals, whereas a method based on a single distance cannot be efficient for more than one.

\subsection{Computed variables and interpretation of the output}\label{sec:computed}

We add variables that are computed from a few others to simulated data with five groups. When $100$ ratios are added to $100$ variables, the proportion of the $10$ nearest neighbors from the same group changes from 0.82 to 0.81 for PLACE and decreases from 0.76 to 0.44 for PCA and from 0.67 to 0.38 for t-SNE and UMAP. The results for weighted sums and copies are similar (Table~S10).

For data sets with eight groups that differ in the means, the rank correlation between the estimated and the true distances between the groups is 0.99 for PLACE, 1.00 for PCA, 0.90 for t-SNE, and 0.77 for UMAP. The values for the spread within the groups are 0.92, 0.96, 0.42, and 0.47. When the data contain only noise, PLACE reports that at most 0.13 of the position has been recovered, so apparent clusters in the visualization should not be interpreted (Supplementary~E.7).
\section{Real Data Analysis}\label{sec:realdata}

Since the latent positions of real data are unknown, we compare the methods of \cref{sec:implementation} by the stability of the output when computed variables are added, by the visualization of known groups, and by the results of subsequent analyses that use the output instead of the original variables.

\subsection{Stability when computed variables are added}\label{sec:stability}

We consider 46 public data sets on salaries, prices, health, personality, customers, and other subjects (Table~S11). To each of them, we add as many variables as it contains. We select three of its variables at random, and each added variable is a ratio of two of them or a weighted sum of all three. The methods are applied to the original and to the extended data without information on which variables were added. We then compute the proportion of the $10$ nearest neighbors of an observation in the first output that are kept in the second output.

\begin{figure}[!htbp]
\centering\spacingset{1}
\includegraphics[width=\textwidth]{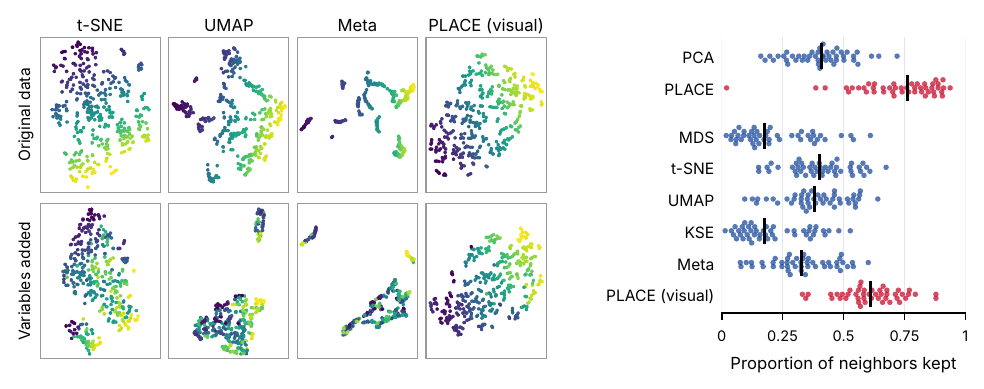}
\caption{Stability of the output when computed variables are added to public data sets. Left: visualizations of $353$ baseball players before and after the addition. Each player has the same color in both rows, which is determined by the location in the upper row, so a method is stable if similar colors remain close in the lower row. Right: proportion of the $10$ nearest neighbors that are kept, where each point is one of 46 data sets and the lines are the medians.}\label{fig:stability}
\end{figure}

From \cref{fig:stability}, we see that PLACE is more stable than every other method for 44 of the 46 data sets. On average, it keeps 0.72 of the neighbors, compared with 0.40 for PCA. Its visualization keeps 0.61, compared with at most 0.40 for the others.

The proportion $R^2(n)$ that PLACE reports for the original data indicates whether the output can be trusted (Figure~S3). Its rank correlation with the proportion of neighbors that PLACE keeps is 0.84 over the 46 data sets. PLACE keeps 0.88 of the neighbors on average if $R^2(n)\ge0.8$, compared with 0.53 if $R^2(n)<0.5$. For the data set with the smallest value, 0.01, every method keeps at most 0.35 of the neighbors. Such a measure is not available for t-SNE and UMAP.

\subsection{Visualization of known groups}\label{sec:signals}

We also compare the visualizations of seven public data sets with known groups that have been used to evaluate t-SNE and UMAP. They contain images of digits, clothes, objects, and faces, word counts for the chapters of religious books, and single cells. The accuracy is the proportion of the $10$ nearest neighbors in the visualization from the same group.

\begin{figure}[!htb]
\centering\spacingset{1}
\includegraphics[width=\textwidth]{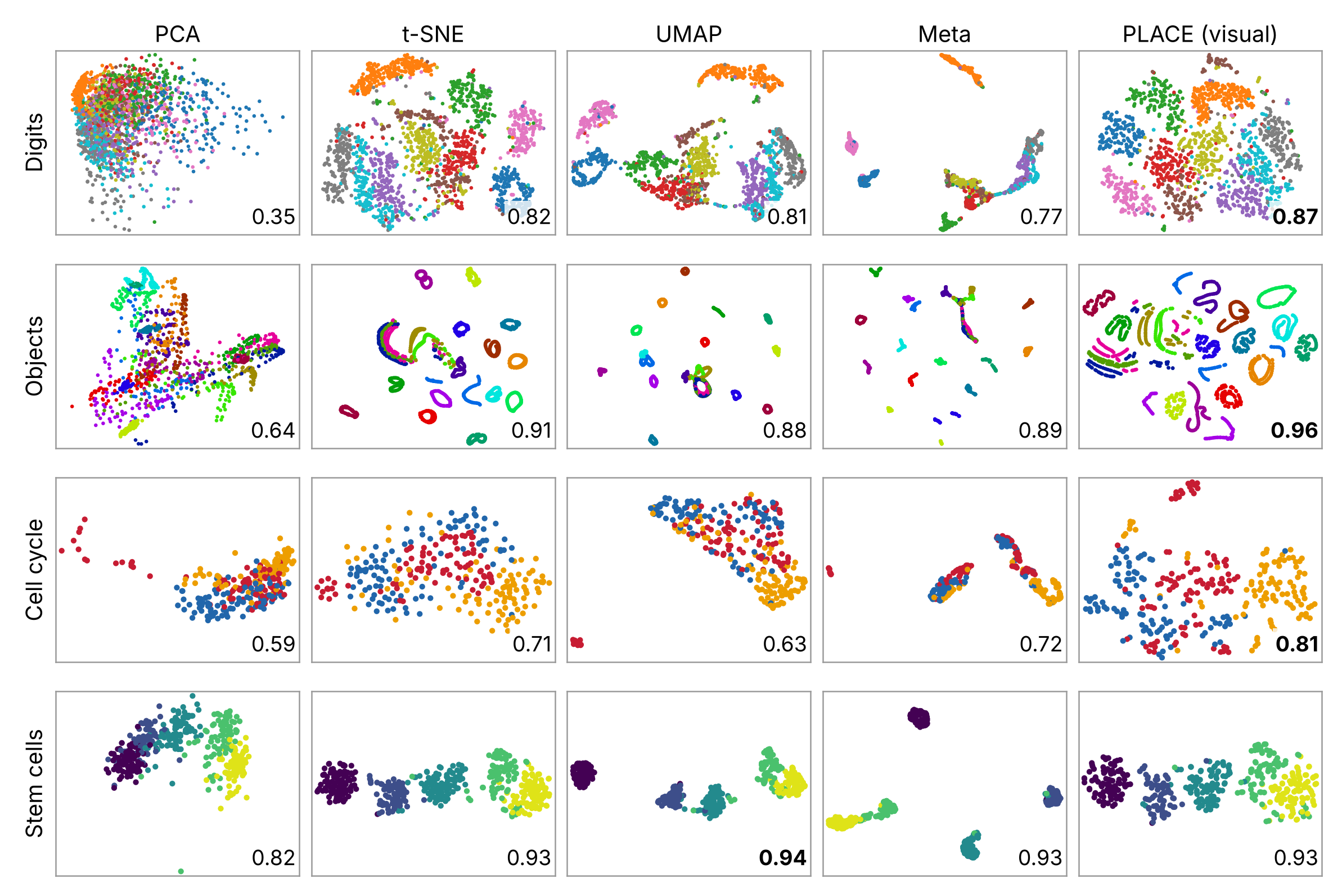}
\caption{Visualizations of four public data sets. The colors show the groups, which are $10$ digits, $20$ objects photographed from different angles, $3$ stages of the cell cycle, and $5$ time points during the differentiation of stem cells, from dark to light. PCA is represented by the first two principal components. The numbers are the proportions of the $10$ nearest neighbors from the same group, and the largest value in each row is in bold.}\label{fig:groups}
\end{figure}

\cref{fig:groups} shows the results for four of the data sets. PLACE separates the $10$ digits and arranges the images of most objects along a curve that corresponds to the rotation of the object. For the stem cells, the five time points appear in the correct order. The average proportion over the seven data sets is 0.79 for PLACE (visual), 0.74 for t-SNE, and 0.71 for UMAP (Table~S12). For 54 further data sets with known classes, the averages are 0.72, 0.71, and 0.71. We also compare $127$ pairs of groups of recordings of engines, bearings, brain activity, speakers, or environmental sounds (Supplementary~F.2). The average AUC is 0.81 for PLACE with the suggested number of dimensions and at most 0.77 for the other methods.

\subsection{Subsequent analyses}\label{sec:downstream}

The output of dimension reduction often replaces the original variables in further analyses. We consider clustering, ordering, two-sample testing, and prediction. \cref{tab:analyses} gives the results, and the details are in Supplementary~F.3.

\begin{table}[!htbp]
\centering\spacingset{1}
\caption{Results of four subsequent analyses that use all standardized variables or the output of each method, where larger values are better. For the prediction, every method has $2$, $5$, or $10$ dimensions, and the results are averaged. The abbreviations are as in \cref{tab:mechanisms}, and the largest value among the methods for dimension reduction is in bold.}\label{tab:analyses}
\footnotesize
\setlength{\tabcolsep}{5pt}
\begin{tabular}{@{}lcccccccc@{}}
\toprule
 & All & \multicolumn{2}{c}{Several dimensions} & \multicolumn{5}{c}{Two dimensions}\\
\cmidrule(lr){3-4}\cmidrule(l){5-9}
 & variables & PCA & PLACE & MDS & t-SNE & UMAP & KSE & PLACE (visual)\\
\midrule
\multicolumn{9}{@{}l}{\emph{Clustering: adjusted Rand index}}\\
Seven data sets & 0.38 & 0.36 & 0.47 & 0.30 & 0.50 & 0.50 & 0.30 & \textbf{0.55}\\
Recordings & 0.01 & 0.01 & 0.10 & 0.01 & 0.02 & 0.02 & 0.02 & \textbf{0.14}\\
\addlinespace[3pt]
\multicolumn{9}{@{}l}{\emph{Ordering: agreement with the known order}}\\
Rotated objects & 0.72 & 0.73 & 0.75 & 0.57 & 0.70 & 0.68 & 0.59 & \textbf{0.77}\\
Stem cells & 0.96 & 0.96 & 0.96 & 0.95 & \textbf{0.97} & 0.71 & \textbf{0.97} & 0.95\\
\addlinespace[3pt]
\multicolumn{9}{@{}l}{\emph{Testing: power at the level $0.05$}}\\
Recordings & 0.54 & 0.55 & \textbf{0.66} & 0.43 & 0.20 & 0.12 & 0.39 & 0.49\\
\addlinespace[3pt]
\multicolumn{9}{@{}l}{\emph{Prediction: variance explained or correct predictions}}\\
Continuous outcomes & 0.47 & \textbf{0.39} & \textbf{0.39} & \textbf{0.39} & 0.22 & 0.29 & 0.34 & --\\
Categorical outcomes & 0.64 & 0.59 & \textbf{0.61} & 0.59 & 0.52 & 0.58 & 0.58 & --\\
\bottomrule
\end{tabular}
\end{table}

In the first analysis, we apply $K$-means to the output for the data sets in \cref{sec:signals} and compare the clusters with the known groups. PLACE (visual) agrees best with the groups, with an average adjusted Rand index \citep{hubert1985comparing} of 0.55 for the seven data sets, compared with 0.50 for t-SNE and UMAP. For the recordings, the existing methods do not find the groups. In the second analysis, we examine whether the output recovers a known order, namely the angles of the rotated objects and the time points of the stem cells. Both outputs of PLACE are more accurate than the other methods for the angles, and all methods except UMAP recover the order of the time points.

In the third analysis, we test whether two groups of recordings have the same distribution by the energy distance \citep{szekely2013energy} between the outputs. The power is 0.66 for PLACE, 0.55 for PCA, and 0.54 for all variables. In the last analysis, we predict outcomes that were removed from the data sets in \cref{sec:stability}. PLACE is as accurate as PCA and MDS for the continuous outcomes and the most accurate method for the categorical outcomes. Since the outcomes are not used in the dimension reduction, the prediction from all variables is more accurate.
\makeatletter\let\sectionbarrier\@fb@secFB\let\@fb@secFB\relax\makeatother
\section{Conclusion and Discussion}\label{sec:discussion}

We introduced PLACE, a pretrained method for dimension reduction. We define the estimand first, through distances between the distributions that generate the observations, and then learn to estimate it from simulated data sets with known positions. In prediction, the outcome is also observed in real data, and pretraining mainly improves the accuracy. The latent positions are identifiable without a parametric model, and the posterior mean is optimal on average over the training distribution.

The estimates depend on the training distribution and on how well the network approximates the posterior mean. Training a larger network on more mechanisms may further improve the accuracy for weak signals (\cref{sec:coverage}). Signals in the joint distribution of three or more variables remain to be examined, and characteristics that affect very few variables have little influence on the position.

Weights for the variables or other distances with a Euclidean representation would lead to other latent positions, for which a network could be trained in the same way. Known differences in time or location could be an additional input for each pair of observations. Contrastive dimension reduction \citep{li2024probabilistic,hawke2026contrastive} seeks structure that is more pronounced in a treatment group than in a control group, which could be defined through the distributions in the two groups.

\section*{Data Availability Statement}
The trained model and the code that reproduces the results are available at \url{https://github.com/DoudouZhou/place}, which also lists the data sources.

\section*{Disclosure Statement}
The author reports no competing interests. Claude Opus 5.6 (Anthropic) was used to write the code, to run the experiments, and to draft the text and the proofs, and Codex (OpenAI) was used to check them. These tools were used to accelerate the research. The author has reviewed the content and takes full responsibility for it.
\makeatletter\let\@fb@secFB\sectionbarrier\makeatother

{\spacingset{1.655}\normalsize\setlength{\bibsep}{0pt plus .3pt}
\bibliography{references}
}

\end{document}